\documentclass[10pt,amsmath,amssymb,aps,twocolumn,prapplied]{revtex4-2}

\usepackage[english]{babel}
\usepackage[utf8]{inputenc}
\usepackage[colorlinks]{hyperref}
\usepackage[T1]{fontenc}
\usepackage{graphicx}
\usepackage{amsmath}
\usepackage{amsfonts}
\usepackage{color}
\usepackage[percent]{overpic}

\def\lsim{\mathrel{\rlap{\lower2pt\hbox{$\sim$}}\raise1.5pt\hbox{$<$}}}

\begin{document}

\title{Role of substrate thermal dissipation in spin-orbit torque-driven skyrmion dynamics}

\date{\today}

\author{W.~Bouckaert}
\affiliation{Laboratoire Albert Fert, CNRS, Thales, Université Paris-Saclay, 91767, Palaiseau, France}

\author{J.~Chilinquinga-Jacome}
\affiliation{Laboratoire Albert Fert, CNRS, Thales, Université Paris-Saclay, 91767, Palaiseau, France}

\author{Y.~Sassi}
\affiliation{Laboratoire Albert Fert, CNRS, Thales, Université Paris-Saclay, 91767, Palaiseau, France}

\author{S.~Collin}
\affiliation{Laboratoire Albert Fert, CNRS, Thales, Université Paris-Saclay, 91767, Palaiseau, France}

\author{F.~Godel}
\affiliation{Laboratoire Albert Fert, CNRS, Thales, Université Paris-Saclay, 91767, Palaiseau, France}

\author{V.~Cros}
\email{vincent.cros@cnrs-thales.fr}
\affiliation{Laboratoire Albert Fert, CNRS, Thales, Université Paris-Saclay, 91767, Palaiseau, France}

\author{N.~Reyren}
\email{nicolas.reyren@cnrs-thales.fr}
\affiliation{Laboratoire Albert Fert, CNRS, Thales, Université Paris-Saclay, 91767, Palaiseau, France}

\begin{abstract}
Magnetic skyrmions are topological spin textures whose current-driven dynamics result from the interplay between spin-orbit torques and thermal effects. While spin-orbit torques govern their motion in metallic multilayers, Joule heating plays a key role in their nucleation, particularly at uncontrolled sites along the track. This thermally driven nucleation limits the maximum current density that can be applied while preserving individual skyrmion dynamics.
In this study, we investigate the role of substrate-mediated heat dissipation in determining the threshold for uncontrolled skyrmion nucleation under nanosecond current pulses. By comparing different substrate configurations, we demonstrate that thermal dissipation strongly influences the maximum sustainable current, before the random generation of skyrmions nucleated everywhere in the tract, later on called global nucleation. A high-resistivity Si substrate ($>200\,\Omega\,\mathrm{m}$), covered by its natural oxide and a 3-nm-thick Al$_2$O$_3$ layer, provides the most favorable conditions among the investigated substrates. With 1.5-ns pulses, global nucleation starts for current densities at which skyrmions reach approximately 140 m/s, compared with 85 m/s for Si with a 280-nm-thick thermally grown SiO$_2$ layer. The substrate also allows higher current densities before irreversible changes in track resistance occur. Our results highlight the critical role of substrate-mediated heat dissipation in controlling thermally induced skyrmion nucleation and defining the limits of current-driven skyrmion dynamics.
\end{abstract}

\maketitle

Magnetic skyrmions in metallic multilayers are promising quasi-particles for conventional or neuromorphic spintronic applications, owing to their stability, small size, and current-driven motion.\cite{fert2017magnetic, lee2023perspective, dacamara2025neuromorphic} In these systems, controlling the number of skyrmions is essential, as unwanted nucleation can interfere with the manipulation and dynamics of individual skyrmions. From a fundamental physics perspective, understanding skyrmion motion and interactions over a broad range of current densities is also of great interest,\cite{mallick2024driving} but is often hindered by thermally induced nucleation arising from Joule heating. Identifying the mechanisms that govern this nucleation and finding ways to suppress it are therefore important both for fundamental studies and potential applications.~\cite{legrand2019thesis,sassi2023thesis}. In this article, we investigate skyrmion tubes (hereafter referred to as skyrmions) in Pt$|$Co$|$Al-based multilayers, focusing on the role of substrate-mediated heat dissipation in controlling thermal nucleation. By comparing different substrates, we show that heat transported away from the magnetic multilayer strongly influences the onset of unwanted nucleation. In addition, improved thermal management reduces the occurrence of irreversible resistance changes, suggesting enhanced protection against thermally induced structural modifications of the multilayer.

After a brief description of the samples, we first investigate current-induced heating under long ($100\,\mu$s) current pulses and determine the current density threshold for irreversible changes in sheet resistance for the different substrate configurations. We then use a thermal model, developed by Curiale \textit{et al.} \cite{curiale2010track} to describe the time evolution of the sample temperature, extract the substrate thermal conductivity, and compare the results with experimental observations. Finally, we investigate the impact of substrate-mediated heat dissipation on skyrmion nucleation under short 1.5-ns current pulses. We show that global nucleation occurs at a velocity of approximately $140$\,m/s for the substrate providing the most efficient heat dissipation, compared with approximately $85$\,m/s on standard Si/SiO$_2$(280\,nm) substrates.

Four different substrate configurations are investigated in this study: Si$_3$N$_4$ (180\,nm), SiO$_2$ (280\,nm) on Si, sapphire, and high-resistivity Si (Si-HR) (see Table\,\ref{SubTable}). The corresponding magnetic multilayers have the following structure {\it Sub}$|$Ta(5)$|$Pt(8)$|$[Co(1.25)$|$Al(3)$|$Pt(3)]$_{10}$, where the numbers in parentheses indicate the nominal layer thickness in nm (unless otherwise specified) and the index 10 indicates that the sequence in square brackets is repeated 10 times. {\it Sub} denotes the substrate position in the stack. 
The Si$_3$N$_4$ sample was deposited approximately one year earlier than the other samples, with a nominal Co thickness of 1.30\,nm instead of 1.25\,nm. The samples grown on SiO$_2$ and sapphire were deposited simultaneously,
while the Si-HR sample was deposited immediately
afterwards under nominally identical conditions. All multilayers were deposited by dc magnetron sputtering at room temperature without subsequent annealing. Further details on the growth conditions can be found in, e.g., Ref.\,\cite{dacamara2025neuromorphic}. 
The different substrate configurations are summarized in Table\,\ref{SubTable}. 
All substrates are commercially available (Siltronix for the Si$_3$N$_4$ and Neyco for the others), except for the Si-HR (in-house fabrication that was inspired by the work of Ref.\,\cite{kumar2025spin}). It consists of a Si wafer that is naturally oxidized in air, without annealing, and subsequently coated in-house with a 3-nm thick Al$_2$O$_3$ layer deposited by ALD \cite{zatko2022almost}. 

\begin{figure}[thb]
\centering
\includegraphics[width=0.85\columnwidth]{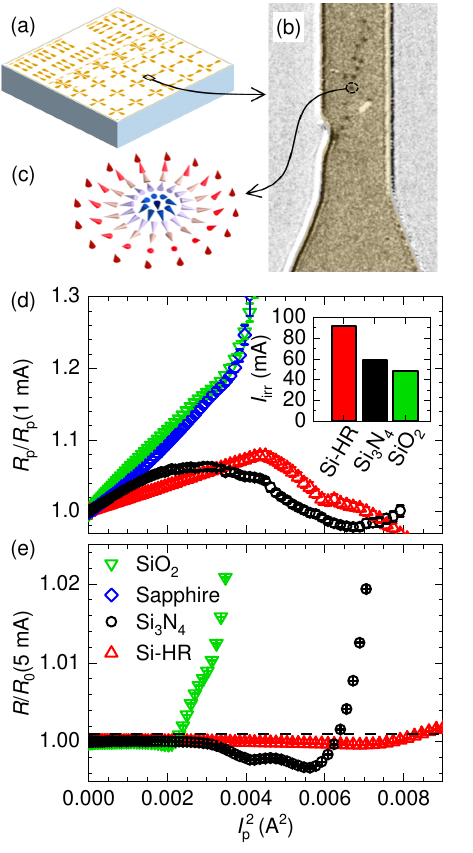}   
\caption{Schematic view of the experiment and resistance variation with current pulses. (a)~Pattern of tracks used in the study. (b)~Polar Kerr micrograph of a 6-$\mu$m wide track (colored in yellow for clarity) hosting skyrmions (dark dots). (c)~Schematic view of the magnetic texture of the skyrmions (cones represent the local magnetization). (d)~Normalized 4-point resistance for increasing current pulse $I_{\rm p}$ amplitude. The inset shows the estimated irreversibility currents $I_{\rm irr}$. (e)~Normalized low current 4-point resistance 5\,s after applying $I_{\rm p}$. The 0.1\% threshold is indicated by a dashed line.}
\label{figSchematic}
\end{figure}

\begin{table*}[tbh]
\centering
\begin{tabular}{l|c|c|c|c}
    \hline
    Substrate (short name) & $K_{\rm ref}$ (W/(m\,K)) & $K_{\rm eff}$ (W/(m\,K)) & $D$ (mm$^2$/s) & Ref.\\
    \hline
    Si(0.28\,mm)$|$SiO$_2$(280) (SiO$_2$) & 1.38 & $22.2\pm 0.5$ & 0.81 & \cite{crystran_silica_properties} \\
    Si(0.3\,mm)$|$Si$_3$N$_4$(180) (SiN) & 35 & $43.3\pm 0.8$ & 16 & 	\cite{nist_silicon_nitride_properties} \\
    Al$_2$O$_3$(0.5\,mm) (Sapphire) & 27 & $34.8\pm 0.6$ & 8.8 & 	\cite{crystran_sapphire_properties} \\
    Si(0.28\,mm)$_{\rho>200\,\Omega\,{\rm m}}|$SiO$_x|$Al$_2$O$_3$(3) (Si-HR) & 150 & $116.8\pm 2.3$ & 90 & 	\cite{aist_silicon_properties} \\
    \hline
\end{tabular}
\caption{List of substrates and their thermal properties. The reference thermal conductivities $K_{\rm ref}$ are representative bulk values from the literature. The thermal diffusivities $D=K_{\rm ref}/(\rho_m C_p)$ are calculated using the corresponding bulk density and specific heat capacity. $K_{\rm eff}$ is the effective thermal conductivity extracted for each substrate stack in the present device geometry. The uncertainties on $K_{\rm eff}$ account only for an estimated uncertainty of 400\,nm in the track width, considering the spatial resolution of the Kerr microscope. The thickness of the native oxide of Si-HR is not precisely known (probably $2$ to $6$\,nm).}
\label{SubTable}
\end{table*}

Following their sputtering deposition, the magnetic multilayers are patterned into tracks using electron beam or ultraviolet lithography followed by ion beam etching: Ar ions, 300\,eV, 0.4\,mA/cm$^2$, $30^\circ$ incidence. During etching, the sample is rotating at 8\,rpm and cooled to $5\,^\circ$C [Fig.\,\ref{figSchematic}(a)]. 
Two types of track geometries are designed for different measurements. Tracks for current-driven skyrmion motion are optimized to balance several requirements: large enough width for reliable skyrmion visualization by Kerr microscopy [larger track are easier to observe, see Fig.\,\ref{figSchematic}(b)], sufficiently small width to achieve high current densities, and low electrical resistance ($\lesssim 200\,\Omega$) to minimize current pulse reflections. These tracks are $5\,\mu$m wide and $36\,\mu$m long, for skyrmion motion observation. A second track geometry has been optimized for quasi dc 4-points electronic transport measurements with 100-$\mu$m long tracks, nominally 6-$\mu$m wide, with probe electrodes separated by $48\,\mu$m.

Four-terminal resistance, $R$, measurements allow the sample itself to be used as a thermometer. We first measure the temperature dependence of the resistance, $R(T)$, between about 200 and 300\,K, at low currents ($<200\,\mu$A, no thermal effect). Since the slope ${\rm d}R/{\rm d}T$ is nearly constant over this range, it is extrapolated to higher temperatures to estimate the sample temperature under current-induced heating. We then perform measurements at room temperature by applying current pulses of increasing amplitude, ranging from 1 to 105\,mA, with a fixed duration of $100\,\mu$s. The resistance, $R_{\rm p}$, is measured during the pulse, starting $35\,\mu$s after the current pulse start [Fig.\,\ref{figSchematic}(d)]. Each current pulse is sent 5 times with 5\,s delay between successive pulses. Following each ``high'' current pulse and a brief delay of $5$\,s, the resistance is measured again using a ``low'' current of $5$\,mA, which produces negligible heating ($<1$\,K) [Fig.\,\ref{figSchematic}(e)]. These measurements reveal a strong dependence on the substrate of the irreversible resistance changes, with threshold currents differing by nearly a factor of two. For our specific geometry, we define an irreversible change as a change in the 4-point sheet resistance by more than 0.1\%. According to this criterion, the Si-HR magnetic multilayer remains unaltered up to 92\,mA, whereas SiO$_2$ MML shows degradation already at 48\,mA, and the SiN MML at an intermediate threshold. For the sapphire-based sample, no post-pulse resistance measurements were performed, and therefore the threshold cannot be determined using the same criterion; accordingly, no corresponding value is reported in the inset of Fig.\,\ref{figSchematic}(d).

\begin{figure}[thb]
\centering
\includegraphics[width=0.85\columnwidth]{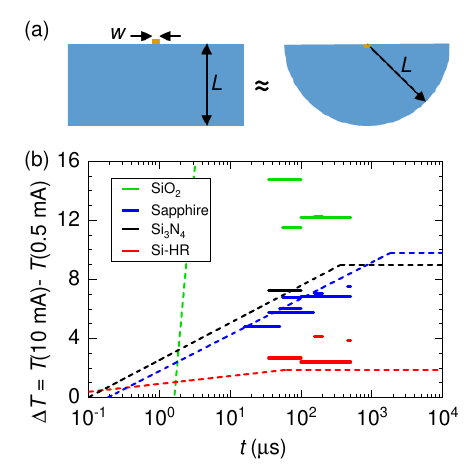}   
\caption{Effective thermal conductivity of the different substrates. (a)~Schematic cross section of a MML track (yellow) on top of a substrate (blue) and the geometrical approximations used for the temperature calculations, considering concentric half-cylinders. (b)~Calculated and measured temperature elevation $\Delta T$ with 10\,mA relative to 0.5\,mA, for different times of application. Horizontal plain line segments are measurements averaged during the time interval corresponding to the line extension, dashed lines are models.}
\label{figDTandK}
\end{figure}

We next investigate the temperature rise as a function of current-pulse duration for a fixed intensity (10\,mA), below the threshold for damage, i.e., before we observe irreversible changes in the sheet resistance of the multilayer. Using the previously measured ${\rm d}R/{\rm d}T$, the resistance increase is converted into a temperature elevation, defined as $\Delta T=T(10\,\mathrm{mA})-T(0.5\,\mathrm{mA})$. The temperature rise increases with pulse duration before gradually approaching saturation. The experimental results are shown in Fig.\,\ref{figDTandK}(b) with the horizontal segments indicating the time interval during which the measurement is averaged. This time dependence is then compared with a simple thermal model, allowing us to estimate the effective thermal conductivity of each substrate.

Using a geometrical approximation based on a semi-circular infinite wire [see Fig.\,\ref{figDTandK}(a)], and assuming that all the dissipated power is transferred to the substrate as heat, we estimate the temperature rise in the track in the stationary regime: $\Delta T = \frac{P}{\pi\,K\,l}\ln\left(\frac{L}{w}\right)$, where $L$ is the substrate thickness, $w$ the track width, $l$ the track length, $P$ the power dissipated in the track and $K$ the substrate thermal conductivity. This approach has been shown to provide a good approximation for very similar configurations.\,\cite{curiale2010track}. Following the treatment done in Ref.\,\cite{curiale2010track}, the time ($t$) evolution of the temperature rise induced by a current step can be expressed as $\Delta T(t) = \frac{P}{2\pi K l}\ln\left(\frac{16Dt}{w_G^2}\right)$, where $w_G\approx w$ is the width of a Gaussian heat profile and $D=K/(\rho_m C_p)$ is the thermal diffusivity (see Table\,\ref{SubTable}). Combining these two expressions, we calculate the expected temperature evolution $\Delta T(t)$ using tabulated parameters. The resulting curves are plotted in Fig.\,\ref{figDTandK}(b).

Since the substrates are not necessarily made of a single material, the thermal model based on a homogeneous substrate must be considered an approximation. This is particularly relevant for the 280-nm-thick SiO$_2$ layer, which has a thermal conductivity $K$ two orders of magnitude lower than that of the underlying Si (see Table\,\ref{SubTable}). Instead, the experimental data indicate a significantly higher effective thermal conductivity, reflecting the contribution of the underlying Si substrate. Conversely, the effective thermal conductivity extracted for Si-HR is slightly lower than the bulk Si value, possibly due to the additional thermal resistance introduced by the native oxide and the 3-nm thick Al$_2$O$_3$ layer. For all the other cases, the model using bulk $K$ value results in a good agreement with the observed values.

The effective thermal conductivity, $K_{\rm eff}$, of each substrate is estimated from the temperature rise measured at long pulse durations, using the steady-state expression (see Table\,\ref{SubTable}). For Si-HR, the resistance is averaged between 100 and 500\,$\mu$s, over which the stationary regime is expected to be reached, in order to improve the measurement precision. The Si substrate thicknesses are approximated 300\,$\mu$m in this estimate. For substrates that have not fully reached thermal equilibrium, the extracted $K_{\rm eff}$ may be overestimated. Nevertheless, comparison with the corresponding bulk values reported in the literature (see Table\,\ref{SubTable}) shows that the model captures the expected trends and provides values of the correct order of magnitude.

The choice of substrate therefore directly impacts thermal dissipation in skyrmion tracks, which in turn plays an important role in determining the current thresholds for skyrmion nucleation, both at engineered defects and at uncontrolled nucleation sites along the track~\cite{finizio2019deterministic,sassi2023thesis}. We define $J_{\rm n,global}$ as the current density above which nucleation becomes widespread along one edge of the track, rapidly resulting in a high skyrmion density throughout the track. 

The transition from nucleation at the notch (described in details in Ref.\,\cite{dacamara2025neuromorphic}) to global nucleation all along the track is abrupt, occurring trough changes in nominal pulse amplitude of as little as 0.1\,TA/m$^2$. The edge along which skyrmions accumulate depends on the current polarity, consistent with the skyrmion Hall effect. Indeed, skyrmions nucleated near the opposite edge may be driven towards that edge, where they subsequently annihilate. 

\begin{figure}[thb]
\centering
\includegraphics[width=0.85\columnwidth]{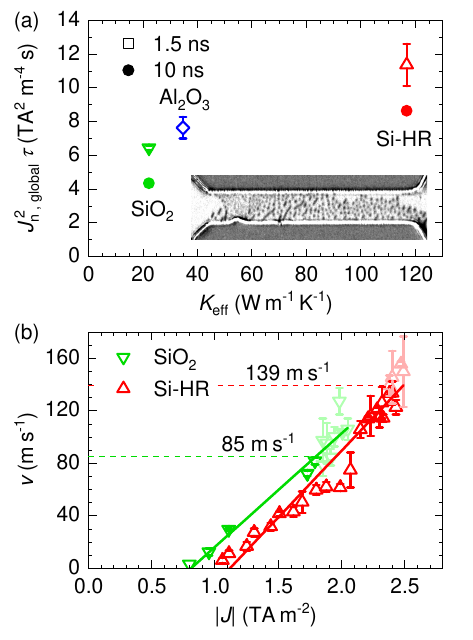}   
\caption{Nucleation and motion of skyrmions on different substrates. (a)~Threshold for global skyrmion nucleation, $J_{\rm n,global}^2\tau$, for different substrates using 1.5-ns and 10-ns current pulses. The inset shows a Kerr micrograph of a track in the global nucleation regime. (b)~Skyrmion velocity $v$ as a function of the current density estimated in the Pt layer $J$ using 1.5-ns current pulses. The dashed lines indicate the velocities at the onset of global nucleation, about $85$\,m/s for SiO$_2$ and $139$\,m/s for Si-HR. Skyrmion velocities measured in the regime where nucleation occurs everywhere are displayed with lighter symbols.}
\label{figSkyrmionProp}
\end{figure}

In a first approximation,  for short pulse durations ($\lsim 100$\,ns), the thermal energy left in the track is proportional to the current density $J$ squared and the duration of the pulse $\tau$. We therefore introduce as an empirical metric for nucleation, $Q=J_{\rm n,global}^2\tau$, $J_{\rm n,global}$ being the threshold current for nucleation all along the track, which is proportional to the dissipated Joule energy density, provided that the electrical resistivity remains comparable across samples and temperature. In Fig.\,\ref{figSkyrmionProp}(a), we compare $Q$ for the different substrates using 1.5-ns and 10-ns current pulses, and find the expected ranking according to $K_{\rm eff}$: a maximum $Q$ is necessary in Si-HR, a minimum in SiO$_2$. The SiN sample is excluded from this comparison because it was deposited separately and characterized under different out-of-plane magnetic field conditions. Although $K_{\rm eff}$ is extracted from measurements using long pulses, it serves as an empirical indicator of the substrate's heat-dissipation capability rather than providing a direct estimate of the temperature rise on the nanosecond timescale. 

When global nucleation occurs (lighter points in Fig.~\ref{figSkyrmionProp}(b)), individual skyrmions can still be tracked by applying alternating current pulses. However, at high skyrmion densities, skyrmion-skyrmion interactions may influence their velocity relative to those of isolated skyrmions. Under identical experimental conditions, using 1.5-ns current pulses, global skyrmion nucleation is observed for current densities corresponding to skyrmion velocities of about $85$\,m/s in SiO$_2$, compared with $139$\,m/s for Si-HR [Fig.~\ref{figSkyrmionProp}(b)]. To the best of our knowledge, this velocity exceeds previously reported values for current-driven skyrmions in conventional ferromagnetic multilayers, which have typically been limited to approximately 100 to 120\,m/s~\cite{woo2016observation,litzius2017skyrmion,juge2019}.
The skyrmion mobilities (slope) remain comparable for the two substrates, whereas the higher nucleation threshold observed on Si-HR is consistent with its more efficient heat dissipation. For 10-ns pulses, global nucleation occurs at velocities of approximately $25\pm4$, $39\pm6$ and $45\pm5$\,m/s for SiO$_2$, sapphire and Si-HR, respectively. These results confirm that the dependence of the nucleation threshold on substrate thermal conductivity follows the same trend for both pulse durations.

In conclusion, we demonstrate that substrate choice and even engineering provides an effective means of controlling thermally induced skyrmion nucleation and extending the range of accessible current-driven dynamics. By improving heat dissipation while maintaining electrical insulation, the high-resistivity Si substrate delays the onset of global skyrmion nucleation, increasing the corresponding velocity threshold from approximately 85 (SiO$_2$ substrate) to about 140\,m/s. This allows individual skyrmions to be investigated at higher current densities and velocities, while also improving the stability of the conducting tracks against irreversible resistance changes. Similar thermal management strategies have recently been implemented in spin Hall nano-oscillators \cite{kumar2025spin}, highlighting their broader relevance to current-induced spintronic phenomena. Further optimization of substrate configurations, combining electrical insulation with enhanced thermal conductivity, could provide additional opportunities to push the limits of current-driven magnetic textures and spintronic devices.

\begin{acknowledgments}
This work was supported by a France 2030 government grant managed by the French
National Research Agency (Grant No. ANR-22-EXSP-0002
PEPR SPIN CHIREX, and Grant No. ANR-22-EXSP-000
PEPR SPIN SPINMAT) and by the Horizon 2020 Framework Program of
the European Commission under the EU project SkyANN
(Reference No. 101135729).
\end{acknowledgments}

%

\end{document}